 \documentclass[final,5p,times,twocolumn]{elsarticle}

\usepackage{amssymb}
\usepackage{lipsum}
\usepackage{multirow}

\usepackage{ulem}
\usepackage{xcolor}
\usepackage[colorlinks=true]{hyperref}
\usepackage{soul}
\usepackage{booktabs}
\usepackage{mathrsfs}
\usepackage{amssymb}
\usepackage{array}
\usepackage{bm}

\usepackage{amsmath,amssymb,color,epsfig,graphicx}
\allowdisplaybreaks[4]

\newcommand{\be}{\begin{equation}}
\newcommand{\ee}{\end{equation}}
\newcommand{\bea}{\setlength\arraycolsep{2pt} \begin{eqnarray}}
\newcommand{\eea}{\end{eqnarray}}
\newcommand{\nn}{\nonumber}

\def\0{{\sst{(0)}}}
\def\1{{\sst{(1)}}}
\def\2{{\sst{(2)}}}
\def\3{{\sst{(3)}}}
\def\4{{\sst{(4)}}}
\def\5{{\sst{(5)}}}
\def\6{{\sst{(6)}}}
\def\7{{\sst{(7)}}}
\def\8{{\sst{(8)}}}
\def\sst#1{{\scriptscriptstyle #1}}

\journal{Physics Letters B}

\begin{document}

\begin{frontmatter}



\title{Dynamical instability and stability of Kalb-Ramond black holes: \\A tale of two curvature couplings}


\author[inst1]{Zhong-Xi Yu}
\ead{zxy@jnnu.edu.cn}

\author[inst1]{Xiang-Yue Guo}

\author[inst1]{Yang Zhang}

\author[inst1]{Mandula Huhe}

\author[inst2]{Hong-Da Lyu}
\ead{hongdalyu@sdu.edu.cn}

\author[inst3,inst4]{Shoulong Li\corref{cor3}}
\cortext[cor3]{Corresponding author. Email: shoulongli@hunnu.edu.cn}

\affiliation[inst1]{organization={College of Physics and Electronic Information Engineering, Jining Normal University},
            addressline={}, 
            city={Wulanchabu},
            postcode={012000}, 
            state={Inner Mongolia},
            country={China}}

\affiliation[inst2]{organization={Key Laboratory of Particle Physics and Particle Irradiation (MOE),
Institute of Frontier and Interdisciplinary Science, Shandong University},
            addressline={}, 
            city={Qingdao},
            postcode={266237}, 
            state={Shandong},
            country={China}}

\affiliation[inst3]{organization={Department of Physics, Key Laboratory of Low Dimensional Quantum Structures and Quantum Control of Ministry of Education, and Institute of Interdisciplinary Studies, Hunan Normal University},
            addressline={}, 
            city={Changsha},
            postcode={410081}, 
            state={Hunan},
            country={China}}

\affiliation[inst4]{organization={Hunan Research Center of the Basic Discipline for Quantum Effects and Quantum Technologies, Hunan Normal University},
            addressline={}, 
            city={Changsha},
            postcode={410081}, 
            state={Hunan},
            country={China}}

\begin{abstract}
Nonminimal couplings of a Kalb-Ramond two-form field to the Ricci tensor or the Ricci scalar admit exact black-hole solutions, offering stringent tests of spontaneous Lorentz symmetry breaking at low energies. However, their physical viability fundamentally depends on their dynamical stability. In this Letter, we perform a systematic linear stability analysis of both classes of solutions, including coupled metric and Kalb-Ramond field perturbations. For the Ricci-tensor coupling, the absence of ghosts in the odd-parity sector requires the Lorentz-violating parameter to lie within $1/2<\ell_1<1$, a parameter region disconnected from the GR limit and incompatible with the Solar-System bounds $|\ell_1|\lesssim10^{-12}$. Consequently, these black holes inevitably suffer from a ghost instability for any nonzero coupling compatible with Solar-System tests. In contrast, for the Ricci-scalar coupling, we establish linear stability against both odd- and even-parity perturbations for $\ell_2<1$, opening up the possibility of further constraining spontaneous Lorentz symmetry breaking in the strong-field gravity regime.
\end{abstract}







\end{frontmatter}




\section{Introduction}

Lorentz symmetry is one of the fundamental symmetries underlying both the Standard Model of particle physics and general relativity (GR). The possibility that this symmetry may be spontaneously broken at high energies has attracted considerable attention, particularly in string theory~\cite{Kostelecky:1988zi,Kostelecky:1995qk}. Such breaking may leave observable imprints at energies far below the scale at which it occurs~\cite{Colladay:1996iz,Colladay:1998fq,Kostelecky:2003fs,Bluhm:2004ep}. Lorentz symmetry has been extensively tested in both the matter and gravitational sectors~\cite{Mattingly:2005re,Kostelecky:2008ts}. In the latter, probes of these low-energy effects range from weak-field tests in the Solar System to strong-field tests with black holes and neutron stars.

In the gravitational sector, a bumblebee-type potential can induce spontaneous Lorentz symmetry breaking by driving a vector or tensor field to acquire a nonzero vacuum expectation value~\cite{Bluhm:2004ep,Altschul:2009ae}. The field is a vector in massive Hellings-Nordtvedt (HN) gravity~\cite{Hellings:1973zz,Luo:2026duf,Annulli:2019fzq} (also known as Einstein-bumblebee gravity) and an antisymmetric rank-two Kalb-Ramond (KR) field~\cite{Kalb:1974yc} in Einstein-Kalb-Ramond (EKR) gravity~\cite{Altschul:2009ae}. Interestingly, in four dimensions, a free massive KR field is dual to a massive vector field~\cite{Hell:2021wzm,Aoki:2022ylc}. The extent to which this correspondence persists in the presence of self-interactions and nonminimal couplings to gravity has attracted recent attention~\cite{Hell:2021wzm,Hell:2026mle}. 

At the level of black-hole solutions, massive HN and EKR gravity exhibit remarkable similarities. In both theories, nonminimal couplings to the Ricci tensor and the Ricci scalar separately admit exact black-hole solutions. In particular, the Ricci-tensor coupling gives rise to black holes with global monopole-like asymptotics~\cite{Casana:2017jkc,Yang:2023wtu,Barriola:1989hx}, whereas the Ricci-scalar coupling leads to asymptotically flat Schwarzschild geometries~\cite{Luo:2026duf,Yu:2025odj}, with the Lorentz-violating parameter entering the metric only through a rescaling of the mass parameter~\cite{An:2024fzf,Chen:2025ypx,Li:2025tcd,Liu:2026kvm}. These geometrical similarities also lead to similar weak-field phenomenology and Solar-System constraints on Lorentz violation in the two theories~\cite{Luo:2026duf,Casana:2017jkc,Yang:2023wtu,Yu:2025odj}. Their strong-field phenomenology has also been extensively investigated, including black-hole shadows and images~\cite{Liu:2024lve,Ou:2026ohc,Kuang:2022xjp,Yang:2025whw}, gravitational lensing~\cite{DCarvalho:2021zpf,Kumar:2025bim,Junior:2024vdk}, neutrino propagation~\cite{Shi:2025rfq,Shi:2025plr}, and periodic orbits and gravitational waveforms~\cite{Shi:2026zxx,Junior:2024tmi}. However, the physical viability of these black-hole solutions as strong-field probes of spontaneous Lorentz symmetry breaking fundamentally depends on their dynamical stability. Previous studies have considered either gravitational perturbations with a fixed KR field~\cite{Deng:2025KR} or KR field perturbations on a fixed Schwarzschild background~\cite{Lyu:2026yrc}. Neither treatment can capture potential instabilities arising from the kinetic mixing between metric and KR field perturbations. Are both classes of black holes dynamically stable within the parameter ranges allowed by Solar-System tests?

The odd- and even-parity decomposition pioneered by Regge and Wheeler~\cite{Regge:1957td} and Zerilli~\cite{Zerilli:1970se} has been widely used to study black-hole stability in $f(R)$ gravity~\cite{DeFelice:2011ka,Motohashi:2011pw}, scalar-tensor~\cite{Kobayashi:2012kh,Kobayashi:2014wsa,Ogawa:2015pea,Ganguly:2017ort}, vector-tensor~\cite{Kase:2018voo,Kase:2018owh,Tsujikawa:2021typ,Mai:2024lgk,DeFelice:2024bdq,Yu:2026ayx} and scalar-vector-tensor theories~\cite{Gannouji:2021oqz,Kase:2023kvq}. Recently, a systematic analysis of odd- and even-parity perturbations was carried out for two classes of black holes with purely radial vector fields in massive HN gravity~\cite{Yu:2026ayx}. Both classes were shown to be linearly stable throughout the parameter ranges allowed by Solar-System tests. Given the striking similarities between the black-hole solutions in massive HN and EKR gravity, one might expect the same conclusion to hold in the latter. This, however, is not the case.

In this Letter, we investigate the linear stability of black holes in EKR gravity by considering coupled perturbations of the metric and the KR field. After briefly reviewing the two classes of black-hole solutions in Sec.~\ref{review}, we first demonstrate in Sec.~\ref{case1} that the black holes associated with the Ricci-tensor coupling inevitably suffer from ghost instabilities within the parameter range allowed by Solar-System tests, and then show in Sec.~\ref{case2} that, in contrast, those associated with the Ricci-scalar coupling can be linearly stable against both odd- and even-parity perturbations over a wide range of the Lorentz-violating parameter. We summarize and discuss our results in Sec.~\ref{conclusion}. Throughout this paper, we adopt geometric units with $G= c= 1$.

\section{Kalb-Ramond black holes}\label{review}

We consider four-dimensional EKR gravity with the action~\cite{Altschul:2009ae,Yu:2025odj}
\bea
{\cal S}&=&\frac{1}{16\pi}\int d^4x\sqrt{-g}\,\Big(R+\gamma_1 B^{\mu\lambda}B^\nu{}_\lambda R_{\mu\nu}+\gamma_2 X R \nn\\ 
&\quad&-\frac{1}{12b^2}H^2 -V(X) \Big)\,.\label{EKR}
\eea
Here $X=B_{\mu\nu}B^{\mu\nu}$, and $H_{\mu\nu\lambda}=3\partial_{[\mu}B_{\nu\lambda]}$ is the field strength of the KR field. The dimensionless constants $\gamma_1$ and $\gamma_2$ characterize the nonminimal couplings to the Ricci tensor and the Ricci scalar, respectively. We adopt the bumblebee-type potential
\be
V(X)=\alpha(\gamma_1^2+\gamma_2^2)(X+b^2)^2\,,\label{potentialfunction}
\ee
where $b$ is a nonzero constant and $\alpha>0$ has dimensions of inverse length squared. The potential is minimized at $X=-b^2$, giving rise to spontaneous Lorentz symmetry breaking. The static, spherically symmetric black holes~\cite{Yang:2023wtu,Yu:2025odj} with a purely electric KR field take the form
\bea
ds^2&=&-h(r)dt^2+\frac{dr^2}{f(r)}+r^2(d\theta^2+\sin^2\theta\,d\varphi^2)\,,\nn \\
B_{(2)}&=&-\phi(r)\,dt\wedge dr\,,\qquad \phi=b\sqrt{\frac{h}{2f}}\,.\label{bfield}
\eea
For this family, the field equations require $\gamma_1\gamma_2=0$~\cite{Yu:2025odj}. The two solutions are
\bea
&&\hspace{-0.5cm} \gamma_2=0:\ h=(1-\ell_1)f=1-\frac{2M_1}{\sqrt{1-\ell_1}\,r}\,, \quad \ell_1=\frac{\gamma_1 b^2}{2} \,,\label{branch1a}\\
&&\hspace{-0.5cm} \gamma_1=0:\ h=f=1-\frac{2M_2}{(1-\ell_2)r}\,, \quad \ell_2=\gamma_2 b^2 \,,\label{branch2a}
\eea
where $M_i$ are the Noether masses~\cite{Yu:2025odj}. Both solutions satisfy $X=-b^2$, $V=dV/dX=0$, and $H_{\mu\nu\lambda}=0$.

\section{Ghost instability with the Ricci-tensor coupling}\label{case1}

We first consider the black-hole solution with global monopole-like asymptotics given by Eq.~\eqref{branch1a}, for which $\gamma_2=0$.  Since the presence of a ghost in any propagating degree of freedom suffices to exclude the corresponding parameter region, we restrict our analysis to the odd-parity perturbations with $l\geq2$.

We perturb the metric and the KR field as
\be
g_{\mu\nu}\to g_{\mu\nu}+\epsilon h_{\mu\nu}\,,\quad B_{\mu\nu}\to B_{\mu\nu}+\epsilon\,\delta B_{\mu\nu}\,.
\ee
where $\epsilon$ is a perturbation parameter. In the Regge-Wheeler gauge~\cite{Regge:1957td}, the odd-parity perturbations take the form
\bea
h_{\mu\nu}^{\mathrm{odd}}&=&\sum_{l,m}
\begin{pmatrix}
0&0&-\dfrac{h_{0,lm}}{\sin\theta}\partial_\varphi&
h_{0,lm}\sin\theta\,\partial_\theta\\
0&0&-\dfrac{h_{1,lm}}{\sin\theta}\partial_\varphi&
h_{1,lm}\sin\theta\,\partial_\theta\\
\ast&\ast&0&0 \\
\ast&\ast&0&0
\end{pmatrix}Y_{lm}\,,
\label{oddg1}\\
\delta B_{\mu\nu}^{\mathrm{odd}}&=&b\sum_{l,m}
\begin{pmatrix}
0&0&-\dfrac{\Psi_{1,lm}}{\sin\theta}\partial_\varphi&
\Psi_{1,lm}\sin\theta\,\partial_\theta\\
0&0&-\dfrac{\Psi_{2,lm}}{\sin\theta}\partial_\varphi&
\Psi_{2,lm}\sin\theta\,\partial_\theta\\
\ast&\ast&0&\Psi_{3,lm}\sin\theta\\
\ast&\ast&\ast&0
\end{pmatrix}Y_{lm}\,,
\label{oddB1}
\eea
where $Y_{lm}$ are real orthonormal spherical harmonics. The entries marked by $\ast$ are determined by the symmetry of $h_{\mu\nu}$ and the antisymmetry of $\delta B_{\mu\nu}$, respectively. All perturbation amplitudes are functions of $t$ and $r$. Substituting the perturbed metric and KR field into the action~\eqref{EKR}, expanding to second order in $\epsilon$, and integrating over the angular variables (see Ref.~\cite{Yu:2026ayx} for the relevant identities), we obtain
\be
{\cal S}={\cal S}_0+\frac{\epsilon^2}{32\pi}
\sqrt{\frac{f}{h}}\sum_{l,m}l(l+1)\int dt\,dr\,L_{lm}^{\mathrm{odd}}
+{\cal O}(\epsilon^3)\,,\label{oddaction1}
\ee
where ${\cal S}_0$ is the background action. Since $\delta X=2B^{\mu\nu}\delta B_{\mu\nu}-2B^{\mu}{}_{\rho}B^{\nu\rho}h_{\mu\nu}^{\mathrm{odd}}=0$ in the odd-parity sector and $V=dV/dX=0$ on the background with $\phi=b\sqrt{h/(2f)}$, the potential does not contribute to the quadratic action. We suppress the indices $lm$ on the perturbation amplitudes below. Using the background equations, in particular $h=(1-\ell_1)f$, and integrating by parts, we find
\begin{align}
L_{lm}^{\mathrm{odd}}={}&L_{H,lm}^{\mathrm{odd}}+
(1-2\ell_1)\left(\dot h_1-h_0'+\frac{2h_0}{r}\right)^2\nn\\
&-\frac{2\sqrt{2}\ell_1}{\sqrt{hf}}\left(\dot h_1-h_0'+\frac{2h_0}{r}\right)
\left[\dot\Psi_1-r^2\sqrt{hf}\left(\frac{\sqrt{hf}}{r^2}\Psi_2\right)'\right]\nn\\
&+\frac{(l-1)(l+2)}{r^2}\Bigg[(1-\ell_1)\left(\frac{h_0^2}{f}-h h_1^2\right) \nn\\
&-2\sqrt{\frac{2h}{f}}\,\ell_1(h_0\Psi_2-h_1\Psi_1)\Bigg]\nn\\
&+\frac{4\ell_1^2}{(1-\ell_1)r^2}\left(\frac{\Psi_1^2}{f}-h\Psi_2^2
-\frac{2h\Psi_3^2}{l(l+1)fr^2}\right)\,,
\label{oddlagrangian1}
\end{align}
where a dot and a prime denote derivatives with respect to $t$ and $r$, respectively. The contribution from the kinetic term $-H^2/(12b^2)$ is given by
\begin{align}
L_{H,lm}^{\mathrm{odd}}={}&\left(\dot\Psi_2-\Psi_1'\right)^2
-\frac{h}{l(l+1)r^2}\left[\Psi_3'+l(l+1)\Psi_2\right]^2 \nn\\
&+\frac{1}{l(l+1)fr^2}\left[\dot\Psi_3+l(l+1)\Psi_1\right]^2\,.
\label{oddkineticH1}
\end{align}

An important feature of Eq.~\eqref{oddlagrangian1} is that the Ricci-tensor coupling introduces a kinetic mixing term proportional to $\dot h_1\dot\Psi_1$ without generating a $\dot\Psi_1^2$ term. To isolate the kinetic term of $\Psi_1$, we introduce an auxiliary field $\chi$~\cite{Kobayashi:2012kh,Kase:2018voo} and rewrite Eq.~\eqref{oddlagrangian1} for $\ell_1\neq1/2$ as
\begin{align}
L_{lm}^{\mathrm{odd}}={}&L_{H,lm}^{\mathrm{odd}}+
2\chi\left(\dot h_1-h_0'+\frac{2h_0}{r}\right)-\frac{\chi^2}{1-2\ell_1}\nn\\
&-\frac{2\sqrt{2}\ell_1}{(1-2\ell_1)\sqrt{hf}}\,\chi
\left[\dot\Psi_1-r^2\sqrt{hf}\left(\frac{\sqrt{hf}}{r^2}\Psi_2\right)'\right]\nn\\
&-\frac{2\ell_1^2}{(1-2\ell_1)hf}
\left[\dot\Psi_1-r^2\sqrt{hf}\left(\frac{\sqrt{hf}}{r^2}\Psi_2\right)'\right]^2\nn\\
&+\frac{(l-1)(l+2)}{r^2}\Bigg[(1-\ell_1)\left(\frac{h_0^2}{f}-h h_1^2\right) \nn\\
&-2\sqrt{\frac{2h}{f}}\,\ell_1(h_0\Psi_2-h_1\Psi_1)\Bigg]\nn\\
&+\frac{4\ell_1^2}{(1-\ell_1)r^2}\left(\frac{\Psi_1^2}{f}-h\Psi_2^2
-\frac{2h\Psi_3^2}{l(l+1)fr^2}\right)\,.
\label{oddlagrangian2}
\end{align}
Varying Eq.~\eqref{oddlagrangian2} with respect to $\chi$ yields
\be
\chi=(1-2\ell_1)\left(\dot h_1-h_0'+\frac{2h_0}{r}\right)
-\sqrt{2}\ell_1
\left[\frac{\dot\Psi_1}{\sqrt{hf}}-r^2\left(\frac{\sqrt{hf}}{r^2}\Psi_2\right)'\right]\,,
\label{oddchi1}
\ee
which, upon substitution into Eq.~\eqref{oddlagrangian2}, recovers Eq.~\eqref{oddlagrangian1}.

Since $f/h$ is constant, integrating $2\chi(\dot h_1-h_0')$ by parts gives $2\chi'h_0-2\dot\chi h_1$ up to boundary terms. The equations of motion for $h_0$ and $h_1$ are then algebraic and yield
\begin{align}
h_0&=-\frac{fr^2}{(1-\ell_1)(l-1)(l+2)}\left(\chi'+\frac{2\chi}{r}\right)
+\frac{\sqrt{2hf}\,\ell_1}{1-\ell_1}\Psi_2\,,\nn \\
h_1&=-\frac{r^2\dot\chi}{(1-\ell_1)h(l-1)(l+2)}
+\frac{\sqrt{2}\ell_1}{(1-\ell_1)\sqrt{hf}}\Psi_1\,.
\label{oddconstraints1}
\end{align}
Eliminating $h_0$ and $h_1$ by means of Eq.~\eqref{oddconstraints1}, we obtain the reduced quadratic Lagrangian
\begin{align}
L_{lm}^{\mathrm{odd}}={}&
\frac{r^2}{(1-\ell_1)h(l-1)(l+2)}
\Bigg[\sqrt{\frac{2h}{f}}\,\ell_1\frac{(l-1)(l+2)}{r^2}\Psi_1-\dot\chi\Bigg]^2  \nn \\
&
-\frac{fr^2}{(1-\ell_1)(l-1)(l+2)} \nn\\
&
\left(\chi'+\frac{2\chi}{r}-\sqrt{\frac{2h}{f}}\,\ell_1\frac{(l-1)(l+2)}{r^2}\Psi_2\right)^2 \nn\\
&-\frac{1}{1-2\ell_1}\left\{\chi+\frac{\sqrt{2}\ell_1}{\sqrt{hf}}
\left[\dot\Psi_1-r^2\sqrt{hf}\left(\frac{\sqrt{hf}}{r^2}\Psi_2\right)'\right]\right\}^2 \nn\\
&+\frac{4\ell_1^2}{(1-\ell_1)r^2}\left(\frac{\Psi_1^2}{f}-h\Psi_2^2
-\frac{2h\Psi_3^2}{l(l+1)fr^2}\right) + L_{H,lm}^{\mathrm{odd}}\,.
\label{oddreduced1}
\end{align}
Defining $\vec{\mathcal X}^{\,\mathrm T}=(\chi,\Psi_1,\Psi_2,\Psi_3)$, we can write the kinetic terms in Eq.~\eqref{oddreduced1} as $\dot{\vec{\mathcal X}}^{\,\mathrm T}{\bm K}\dot{\vec{\mathcal X}}$, where the kinetic matrix ${\bm K}$ is diagonal with components
\bea
K_{11}&=&\frac{r^2}{(1-\ell_1)h(l-1)(l+2)}\,,\quad
K_{22}=-\frac{2\ell_1^2}{hf(1-2\ell_1)}\,,\nn\\
K_{33}&=&1\,,\quad
K_{44}=\frac{1}{l(l+1)fr^2}\,.
\eea
For $\ell_1<1$ with $\ell_1\neq0,1/2$, the kinetic matrix is nondegenerate, indicating that four degrees of freedom propagate in the odd-parity sector. Since $h,f>0$ outside the event horizon, $K_{11}$, $K_{33}$, and $K_{44}$ are all positive. The absence of ghosts therefore requires $K_{22}>0$, which yields
\be
\frac{1}{2}<\ell_1<1\,.
\label{oddghost1}
\ee
Remarkably, this interval is disconnected from the GR limit and is in sharp conflict with the Solar-System bounds $|\ell_1|\lesssim10^{-12}$~\cite{Yang:2023wtu,Yu:2025odj}. For any nonzero $\ell_1<1/2$, we have $K_{22}<0$, implying that a ghost is present even for arbitrarily weak Ricci-tensor coupling. At $\ell_1=0$, the kinetic mixing vanishes and $\Psi_1$ becomes nondynamical. The special case $\ell_1=1/2$, for which the auxiliary-field formulation becomes singular, lies well outside the observationally allowed region and will not be considered further. Thus, the odd-parity perturbations with $l\geq2$ alone suffice to rule out this class of black holes for all nonzero values of $\ell_1$ compatible with Solar-System tests.

The origin of this ghost can be understood by comparing the present results with those in massive HN gravity~\cite{Yu:2026ayx}. Although the Ricci-tensor coupling gives rise to the same black-hole geometry in both theories up to a redefinition of the Lorentz-violating parameter, their kinetic structures are qualitatively different. In massive HN gravity, the odd-parity vector perturbation acquires its own kinetic term from the Maxwell-type field strength, allowing the kinetic matrix to remain positive definite for sufficiently weak coupling. In EKR gravity, the antisymmetry of $H_{\mu\nu\lambda}$ precludes time derivatives of $\delta B_{ta}$ ($a=\theta,\varphi$) in the KR kinetic term. The Ricci-tensor coupling nevertheless induces a kinetic mixing between $\delta B_{ta}$ and the metric perturbation, rendering the otherwise nondynamical mode $\Psi_1$ dynamical with a negative kinetic coefficient even for arbitrarily weak nonzero coupling. It is therefore natural to ask whether a similar discrepancy arises for the Ricci-scalar coupling.

\section{Linear stability with the Ricci-scalar coupling}\label{case2}

We now turn to the black-hole solution with the Ricci-scalar coupling given by Eq.~\eqref{branch2a}. Unlike the Ricci-tensor coupling, the Ricci-scalar coupling enters the gravitational action through the combination $(1+\gamma_2 X)R$. On the background, $X=-b^2$ and hence the coefficient of $R$ reduces to $1-\ell_2$. Throughout this section, we set $\gamma_1=0$.

\subsection{Odd-parity perturbations}\label{sec:IIodd}

For the background~\eqref{branch2a}, we have $h=f$ and $B_{tr}=-b/\sqrt{2}$. Since $\delta X=0$ in the odd-parity sector and the background Ricci scalar vanishes, the Ricci-scalar coupling simply rescales the quadratic Einstein-Hilbert action by a factor of $1-\ell_2$. Using the perturbation decomposition~\eqref{oddg1} and~\eqref{oddB1}, we obtain the quadratic Lagrangian
\begin{align}
L_{lm}^{\mathrm{odd}}=&L_{H,lm}^{\mathrm{odd}}+(1-\ell_2)\Bigg[\left(\dot h_1-h_0'+\frac{2h_0}{r}\right)^2\nn\\
&+\frac{(l-1)(l+2)}{r^2}\left(\frac{h_0^2}{f}-fh_1^2\right)\Bigg]\,,
\label{IIoddL}
\end{align}
where $L_{H,lm}^{\mathrm{odd}}$ is given by Eq.~\eqref{oddkineticH1} with $h=f$. In sharp contrast to Eq.~\eqref{oddlagrangian1}, the metric and KR field perturbations are completely decoupled, and the kinetic mixing responsible for the ghost instability in Sec.~\ref{case1} is absent.

\subsubsection{Modes with $l\geq2$}\label{sec:IIodd2}

Following the same procedure as in Sec.~\ref{case1}, we introduce two auxiliary fields $\chi$ and $\Psi$ satisfying
\be
\chi=\dot h_1-h_0'+\frac{2h_0}{r}\,,\qquad
\Psi=\dot\Psi_2-\Psi_1'\,.
\label{IIoddchi}
\ee
After integration by parts, the equations of motion for $h_0$ and $h_1$ reduce to Eq.~\eqref{oddconstraints1} with $\ell_1=0$, while those for $\Psi_1$ and $\Psi_2$ yield
\be
l(l+1)\Psi_1=-\dot\Psi_3-r^2f\Psi'\,,\quad
l(l+1)\Psi_2=-\Psi_3'-\frac{r^2}{f}\dot\Psi\,.
\label{IIoddconstraints}
\ee
Eliminating these four nondynamical variables, we find that all terms involving $\Psi_3$ reduce to total derivatives, reflecting the gauge invariance of the quadratic KR action in the odd-parity sector. The reduced quadratic Lagrangian reads
\begin{align}
L_{lm}^{\mathrm{odd}}=&(1-\ell_2)\Bigg\{\frac{r^2}{(l-1)(l+2)}\left[\frac{\dot\chi^2}{f}-f\left(\chi'+\frac{2\chi}{r}\right)^2\right]-\chi^2\Bigg\}\nn\\
&+\frac{1}{l(l+1)}\left[\frac{r^2}{f}\dot\Psi^2-r^2f\Psi'^2-l(l+1)\Psi^2\right]\,.
\label{IIoddred}
\end{align}
Thus, the odd-parity sector carries two propagating degrees of freedom, as in massive HN gravity~\cite{Yu:2026ayx}, in contrast to the four propagating degrees of freedom found in Sec.~\ref{case1}. The gravitational master variable $r\chi$ obeys the Regge-Wheeler equation~\cite{Regge:1957td}, whereas $\Psi Y_{lm}$ satisfies the massless Klein-Gordon equation on the Schwarzschild background.

From Eq.~\eqref{IIoddred}, the absence of ghosts requires
\be
\ell_2<1\,.
\label{IIoddghost}
\ee
For local plane waves proportional to $e^{i(kr-\omega t)}$, the squared radial and angular propagation speeds of both modes are given by
\be
c_r^2=\frac{\omega^2}{f^2k^2}=1\,,\quad c_\Omega^2=\frac{r^2\omega^2}{fl(l+1)}=1\,,
\ee
in the large-$k$ and large-$l$ limits, respectively. Hence, both radial and angular gradient instabilities are absent. Moreover, for Eq.~\eqref{IIoddghost}, the canonical energy associated with Eq.~\eqref{IIoddred} is manifestly nonnegative, excluding exponentially growing finite-energy modes under boundary conditions for which the boundary terms vanish.

\subsubsection{Dipole and monopole modes}\label{sec:IIodd01}

For $l=1$, the metric perturbations no longer propagate. Their equations of motion yield $\chi=C/r^2$, where $C$ is an integration constant associated with a stationary perturbation of the black-hole angular momentum. The KR perturbation remains dynamical and is governed by the second line of Eq.~\eqref{IIoddred} with $l=1$.

Unlike a vector field, the KR field also admits an odd-parity monopole perturbation. For $l=0$, only $\delta B_{\theta\varphi}=b\Psi_3\sin\theta\,Y_{00}$ survives, and the corresponding quadratic action is given by
\be
{\cal S}_{00}^{(2)}=\frac{1}{32\pi}\int dt\,dr\,\frac{1}{r^2}\left(\frac{\dot\Psi_3^2}{f}-f\Psi_3'^2\right)\,.
\label{IIoddmonopole}
\ee
Both the dipole and monopole KR modes possess positive kinetic energy and propagate radially at the speed of light. We thus conclude that the odd-parity sector is linearly stable for all multipoles provided that Eq.~\eqref{IIoddghost} is satisfied.

\subsection{Even-parity perturbations}\label{sec:IIeven}

The even-parity perturbations of the metric and the KR field in the Regge-Wheeler gauge take the form
\bea
h_{\mu\nu}^{\mathrm{even}}&=&\sum_{l,m}
\begin{pmatrix}
-hH_{0,lm}&H_{1,lm}&0&0\\
H_{1,lm}&f^{-1}H_{2,lm}&0&0\\
0&0&r^2K_{lm}&0\\
0&0&0&r^2K_{lm}\sin^2\theta
\end{pmatrix}Y_{lm}\,,
\nn \\
\delta B_{\mu\nu}^{\mathrm{even}}&=&b\sum_{l,m}
\begin{pmatrix}
0&\Phi_{1,lm}&\Phi_{2,lm}\partial_\theta&\Phi_{2,lm}\partial_\varphi\\
\ast&0&\Phi_{3,lm}\partial_\theta&\Phi_{3,lm}\partial_\varphi\\
\ast&\ast&0&0\\
\ast&\ast&0&0
\end{pmatrix}Y_{lm}\,,
\label{evenB2}
\eea
where the entries marked by $\ast$ follow from the antisymmetry of $\delta B_{\mu\nu}$. In contrast to the odd-parity sector, the linear perturbation of the KR norm no longer vanishes identically. In massive HN gravity, the vector norm was held fixed in Ref.~\cite{Liu:2026cxs} and allowed to fluctuate in Ref.~\cite{Yu:2026ayx}. Following the latter, we allow the KR norm to fluctuate and introduce the dimensionless variable $\sigma$ through
\be
\frac{\delta X}{b^2}=\sum_{l,m}\sigma_{lm}Y_{lm}\,,\quad
\sigma_{lm}=2\sqrt{2}\Phi_{1,lm}+H_{0,lm}+H_{2,lm}\,.
\label{IIsigma}
\ee
Since the background norm is constant, $\sigma_{lm}$ is invariant under infinitesimal coordinate transformations. We suppress the indices $lm$ below.

As in massive HN gravity~\cite{Yu:2026ayx}, the Ricci-scalar coupling introduces a mixing term proportional to $\delta X\,\delta R$ in the quadratic action. To eliminate this mixing, we replace $\Phi_1$ with $\sigma$ using Eq.~\eqref{IIsigma} and redefine the metric perturbation as
\be
\widehat h_{\mu\nu}=h_{\mu\nu}^{\mathrm{even}}+\frac{\ell_2}{1-\ell_2}g_{\mu\nu}\sigma Y_{lm}\,.
\label{IIshift}
\ee
This field redefinition corresponds to the linearization of the conformal transformation $\widetilde g_{\mu\nu}=(1+\gamma_2 X)g_{\mu\nu}$ up to a constant background rescaling.
Expressing the quadratic action in terms of $\widehat h_{\mu\nu}$ and $\sigma$ and integrating by parts, we obtain
\be
L_{lm}^{\mathrm{even}}=(1-\ell_2)L_{\rm GR}+L_{H,lm}^{\mathrm{even}}+L_{\sigma,lm}^{\mathrm{even}}\,,\label{IIevenLtotal}
\ee
where $L_{\rm GR}$ is the vacuum GR quadratic Lagrangian given in Ref.~\cite{Yu:2026ayx}, evaluated at $h=f$ for $\widehat h_{\mu\nu}$. Extracting an overall factor of $1/(32\pi)$ from the quadratic action, we find
\begin{align}
L_{\sigma,lm}^{\mathrm{even}}=&\frac{3\ell_2^2}{1-\ell_2}
\left[\frac{r^2}{f}\dot\sigma^2-r^2f\sigma'^2-l(l+1)\sigma^2\right]-2\alpha\ell_2^2r^2\sigma^2\,,\nn\\
L_{H,lm}^{\mathrm{even}}=&l(l+1)(\dot\Phi_3-\Phi_2'+\Phi_1)^2\,.
\label{IIevenL}
\end{align}
Here $2\sqrt{2}\Phi_1=(1+\ell_2)\sigma/(1-\ell_2)-\widehat H_0-\widehat H_2$, where $\widehat H_0$ and $\widehat H_2$ are the corresponding amplitudes of $\widehat h_{\mu\nu}$.

Despite the field redefinition~\eqref{IIshift}, the metric and norm perturbations remain coupled through $L_{H,lm}^{\mathrm{even}}$. For $l\geq1$, the only independent nonvanishing components of the perturbed field strength are $\delta H_{tra}=b(\dot\Phi_3-\Phi_2'+\Phi_1)\partial_aY_{lm}$, with $a=\theta,\varphi$. Variation with respect to $\Phi_2$ and $\Phi_3$ gives
\be
\partial_r(\dot\Phi_3-\Phi_2'+\Phi_1)=\partial_t(\dot\Phi_3-\Phi_2'+\Phi_1)=0\,.
\ee
Hence, the combination $\dot\Phi_3-\Phi_2'+\Phi_1$ is a constant, which must vanish for finite-energy perturbations. For $l=0$, the field-strength perturbation vanishes identically. Consequently, the metric and norm perturbations decouple for all multipoles, and no independent propagating degree of freedom arises from the KR field strength.

Interestingly, despite the absence of the Maxwell-like mode present in massive HN gravity~\cite{Yu:2026ayx}, the reduced quadratic Lagrangian for the norm perturbation coincides with its HN counterpart under the replacement $\ell_1^{\rm HN}\to-\ell_2$. In particular, the kinetic coefficient transforms as
\be
\frac{3(\ell_1^{\rm HN})^2}{1+\ell_1^{\rm HN}}
\quad\longrightarrow\quad
\frac{3\ell_2^2}{1-\ell_2}\,.
\ee
The relative minus sign originates from the opposite signs of the background norms of the radial vector and KR fields, for which $X=b^2$ and $X=-b^2$, respectively.

\subsubsection{Modes with $l\geq2$}\label{sec:IIeven2}

The metric perturbations $\widehat h_{\mu\nu}$ reduce to a single gravitational degree of freedom governed by the Zerilli equation~\cite{Zerilli:1970se}. Together with the norm perturbation $\sigma$, the even-parity sector thus carries two propagating degrees of freedom for $\ell_2\neq0$, compared with three in massive HN gravity~\cite{Yu:2026ayx}.

From Eqs.~\eqref{IIevenLtotal} and~\eqref{IIevenL}, the absence of ghosts requires
\be
1-\ell_2>0\,,\qquad \frac{3\ell_2^2}{1-\ell_2}>0\,.
\ee
For $\ell_2\neq0$, both conditions are satisfied provided that Eq.~\eqref{IIoddghost} holds. As in the odd-parity sector, the squared radial and angular propagation speeds of both modes are given by
\be
c_r^2=\frac{\omega^2}{f^2k^2}=1\,,\quad c_\Omega^2=\frac{r^2\omega^2}{fl(l+1)}=1\,,
\ee
in the large-$k$ and large-$l$ limits, respectively. Hence, both modes are free of radial and angular gradient instabilities.

At finite $l$, the stability of the gravitational mode follows from the positivity of the Zerilli potential outside the event horizon. The norm perturbation satisfies the massive Klein-Gordon equation with an effective mass squared $m_\sigma^2=2\alpha(1-\ell_2)/3$. Since $\alpha>0$, the no-ghost condition~\eqref{IIoddghost} also ensures that $m_\sigma^2>0$. The canonical energy associated with the norm perturbation is given by
\be
E_\sigma=\frac{3\ell_2^2}{1-\ell_2}\int_{r_{\rm h}}^\infty dr\,
\Bigg[\frac{r^2}{f}\dot\sigma^2+r^2f\sigma'^2+\left(l(l+1)+r^2m_\sigma^2\right)\sigma^2\Bigg]\,,
\label{IIenergy}
\ee
where $r_{\rm h}$ is the horizon radius. Under the condition~\eqref{IIoddghost}, this energy is manifestly nonnegative, even in the limit $\alpha=0$.

\subsubsection{Dipole and monopole modes}\label{sec:IIeven01}

For $l=1$ and $l=0$, the vacuum GR sector carries no propagating degrees of freedom. The only propagating mode for $\ell_2\neq0$ is therefore the norm perturbation $\sigma$, whose quadratic Lagrangian is given by Eq.~\eqref{IIevenL} with $l=1$ and $l=0$, respectively. For both multipoles, $\sigma$ propagates radially at the speed of light and possesses nonnegative canonical energy under the same conditions as for $l\geq2$.

Combining the results for both parity sectors, we conclude that the Schwarzschild black hole~\eqref{branch2a} admits no exponentially growing finite-energy modes for vanishing boundary flux provided that Eq.~\eqref{IIoddghost} is satisfied. At $\ell_2=0$, both the nonminimal coupling and the symmetry-breaking potential vanish. The norm perturbation is then nondynamical, and the stability of the remaining modes is independent of $\alpha$.

\section{Conclusions and discussion}\label{conclusion}

In this work, we have investigated the linear stability of two classes of black holes in EKR gravity with spontaneous Lorentz symmetry breaking. Despite their common origin in nonminimal couplings between the KR field and curvature, the two classes exhibit markedly different stability properties. For the Ricci-tensor coupling, the absence of ghosts in the odd-parity sector requires $1/2<\ell_1<1$, in sharp conflict with the Solar-System bounds $|\ell_1|\lesssim10^{-12}$. Consequently, a ghost instability is inevitable even for arbitrarily weak nonzero coupling. This result calls into question the physical viability of this class of KR black holes, whose observational signatures have been investigated in a number of studies (see Ref.~\cite{Yang:2023wtu} and subsequent works citing it). In contrast, for the Ricci-scalar coupling, a systematic analysis of both odd- and even-parity perturbations establishes the linear stability of the Schwarzschild-like black hole~\cite{Yu:2025odj} for all multipoles provided that $\ell_2<1$.

Despite the striking similarities between the black-hole geometries in EKR and massive HN gravity~\cite{Yu:2026ayx}, their perturbative dynamics exhibit qualitative differences, as summarized in Table~\ref{tab:dof}. For the Ricci-tensor coupling, the kinetic mixing between the metric and the KR field activates an otherwise nondynamical mode, leading to a ghost instability absent in its vector counterpart at weak coupling. For the Ricci-scalar coupling, both theories admit linearly stable black holes. Although the two theories share the same number of propagating degrees of freedom in the odd-parity sector for $l\geq2$, EKR gravity carries one fewer propagating degree of freedom in the even-parity sector. Nevertheless, the reduced quadratic actions for the field norm perturbations exhibit a remarkable correspondence under the replacement $\ell_1^{\rm HN}\to-\ell_2$.

\begin{table}[t]
\centering
\caption{Number of propagating degrees of freedom for $l\geq2$ and the presence of ghost and gradient instabilities for sufficiently weak nonzero couplings in EKR and massive HN gravity~\cite{Yu:2026ayx}. Here $B_{\mu\nu}$ and $A_\mu$ denote the KR field and the vector field, respectively. A dash indicates that the corresponding analysis is not pursued since a ghost has already been identified in the odd-parity sector.}
\label{tab:dof}
\begin{tabular*}{\columnwidth}{@{\extracolsep{\fill}}ccccc@{}}
\hline\hline
\multirow{2}{*}{\shortstack{Curvature\\coupling}} &
\multicolumn{2}{c}{Degrees of freedom} &
\multirow{2}{*}{Ghost} &
\multirow{2}{*}{\shortstack{Gradient\\instability}} \\
\cline{2-3}
& Odd & Even & & \\
\hline
$B^{\mu\lambda}B^\nu{}_\lambda R_{\mu\nu}$ & 4 & $-$ & Yes & $-$ \\
$A^\mu A^\nu R_{\mu\nu}$ & 2 & 3 & No & No \\
$B^{\mu\nu}B_{\mu\nu}R$ & 2 & 2 & No & No \\
$A^\mu A_\mu R$ & 2 & 3 & No & No \\
\hline\hline
\end{tabular*}
\end{table}

This correspondence can be understood from the conformal transformation to the Einstein frame for the Ricci-scalar coupling~\cite{Li:2025gna}. In both theories, the transformation generates a kinetic term for the field norm with the same functional dependence on the nonminimal coupling. While the Maxwell-type kinetic term of the vector field is conformally invariant in four dimensions, the kinetic term of the KR field is not. Moreover, in the presence of minimally coupled matter in the original frame, the conformal transformation induces a coupling between the field norm and matter, which may have important implications for the internal structure of neutron stars. Recent studies in massive HN gravity have shown that significant deviations from GR can arise in neutron-star structure even within the parameter ranges allowed by Solar-System tests~\cite{Luo:2026duf,Luo:2026oxw}. It would be interesting to investigate whether similar effects arise in EKR gravity and to explore the prospects for further constraining spontaneous Lorentz symmetry breaking in the strong-field regime.

\appendix


\section*{Acknowledgements}
We are grateful to Zhan-Feng Mai and Ke Yang for useful discussions. 
S.L. were supported in part by the National Natural Science Foundation of China (No.~12105098, No.~12481540179), and by the Excellent Young Scholars Program of the Hunan Provincial Department of Education under Grant No. 25B0092. 
Z.X.Y is supported in part by the Doctoral Innovation Research Fund of Jining Normal University under Grant No.~jsbsjj202623.
H-D.L. is supported in part by National Natural Science Foundation of China Grants No.~12447134 and Postdoctoral Innovation Project of Shandong Province SDCXZG-202503036.







\end{document}